 \documentclass[smallabstract,smallcaptions]{dccpaper}

\usepackage{epsfig}
\usepackage{amsmath}
\usepackage{amssymb}
\usepackage{color}
\usepackage{url}

\usepackage{colortbl}
\usepackage{float}
\usepackage{algorithm}
\usepackage{algpseudocode}
\usepackage{placeins}
\usepackage{wrapfig}
\usepackage{needspace}
\usepackage{booktabs}
\usepackage{multirow}
\usepackage{array}
\usepackage[table]{xcolor}
\usepackage{bm}
\newlength{\figurewidth}
\newlength{\smallfigurewidth}

\usepackage{graphicx}
\usepackage{amsmath}
\usepackage{amssymb}
\usepackage{subcaption}

\newlength\panelwidth
\usepackage{pgfplots}
\pgfplotsset{compat=1.18}
\definecolor{selectedrow}{RGB}{224,238,249}
\usepackage{subcaption}
\usetikzlibrary{positioning,fit,calc,backgrounds,arrows.meta}
\begin{document}


\title
{
\large
\textbf{Alleviating Storage Bottlenecks in Cosmological Simulations via Science-Preserving Lossy Compression}
}

\author{%
Chenwei Hou$^{1}$, Bing Lu$^{2,4}$, Fantao Zhu$^{2,4}$, 
Qiao Wang$^{3,5}$, Jinyang Liu$^{1}$,\\
Dingwen Tao$^{2}$, Guangming Tan$^{2}$, Minyi Guo$^{1}$\\[6pt]
\begin{minipage}{\linewidth}
\centering
\small
$^{1}$Shanghai Jiao Tong University, Shanghai, 200240, China\\[3pt]
$^{2}$Institute of Computing Technology, Chinese Academy of Sciences, Beijing, 100190, China\\[3pt]
$^{3}$National Astronomical Observatories, Chinese Academy of Sciences,\\
Beijing, 100101, China\\[3pt]
$^{4}$School of Computer Science and Technology, University of Chinese Academy of Sciences, Beijing, 100049, China\\[3pt]
$^{5}$School of Astronomy and Space Science, University of Chinese Academy 
\\of Sciences, Beijing, 100048, China
\end{minipage}
}
\newcommand{\thiswork}{APZ}

\maketitle
\thispagestyle{empty}

\begin{abstract}
Targeting support next-generation galaxy surveys, large-scale cosmological simulations are being conducted at increasingly finer resolutions, producing massive particle datasets that strain storage and I/O systems. 
Prior studies exploit spatial ordering to improve position compression, but those methodologies cannot be generalized to all physical domains such as velocity. 
We present \thiswork{}, an error-bounded lossy compressor that adapts to cosmological particle data with multiple domains and formats. 
For datasets with persistent IDs, \thiswork{} exploits the ID-encoded initial lattice structure to expose multidimensional correlations and improve data locality in the ID, position, and velocity fields.
For ID-free datasets, \thiswork{} reorders velocities among particles with identical reconstructed positions, exploiting their interchangeability to enhance local correlation and improve compressibility.
Experiments show that \thiswork{} achieves up to 235\% higher compression ratios over the evaluated baselines on different cosmological datasets.
We further integrate \thiswork{} into HyperMillennium (a representative cosmological application) workflow and validate its significant storage savings with negligible impacts on end-to-end performance and downstream analysis.
\end{abstract}

\section{Introduction}
Cosmological simulations are an indispensable method for understanding the formation and evolution of cosmic structures, testing cosmological models, and interpreting observations from galaxy surveys~\cite{angulo2022large,habib2016hacc}. 
Driven by the precision demands of next-generation galaxy surveys, cosmological simulations increasingly cover larger volumes at finer resolution, generating massive datasets and placing substantial pressure on storage capacity and I/O bandwidth~\cite{hypermillennium}.
For example, HyperMillennium (HM)~\cite{hypermillennium} is a state-of-the-art dark-matter-only cosmological $N$-body simulation that evolves approximately 4.2 trillion particles within a comoving box of side length $2.5\,h^{-1}\,\mathrm{Gpc}$. HM provides a foundation for constructing mock galaxy catalogs that capture large-scale clustering while resolving the haloes hosting faint galaxies. 
However, tracking this vast particle population produces approximately 12 PB of particle data from just 100 outputs spanning redshifts $z=20.4$ to $z=0$~\cite{hypermillennium}.
Similar challenges arise in simulations performed with the Hardware/Hybrid Accelerated Cosmology Code (HACC), a framework designed for large-scale cosmological simulations on diverse supercomputing architectures~\cite{habib2016hacc}, which evolves more than one trillion particles and generates over 5 PB of simulation data and analysis products~\cite{heitmann2019outer}.

Cosmological particle outputs typically record each particle's position and velocity. Some datasets such as HM additionally retain persistent particle identifiers (IDs) to enable tracking of the same particles across simulation outputs, which further exacerbates the compression ratio, because the IDs is high entropy as simulation gradually evolve. 
Retaining, transferring, and repeatedly accessing these outputs for downstream scientific analysis incurs substantial storage and data-movement costs.
\setlength{\intextsep}{4pt}
\setlength{\columnsep}{10pt}

\begin{wrapfigure}{r}{0.58\linewidth}
    \centering
    \includegraphics[width=\linewidth]{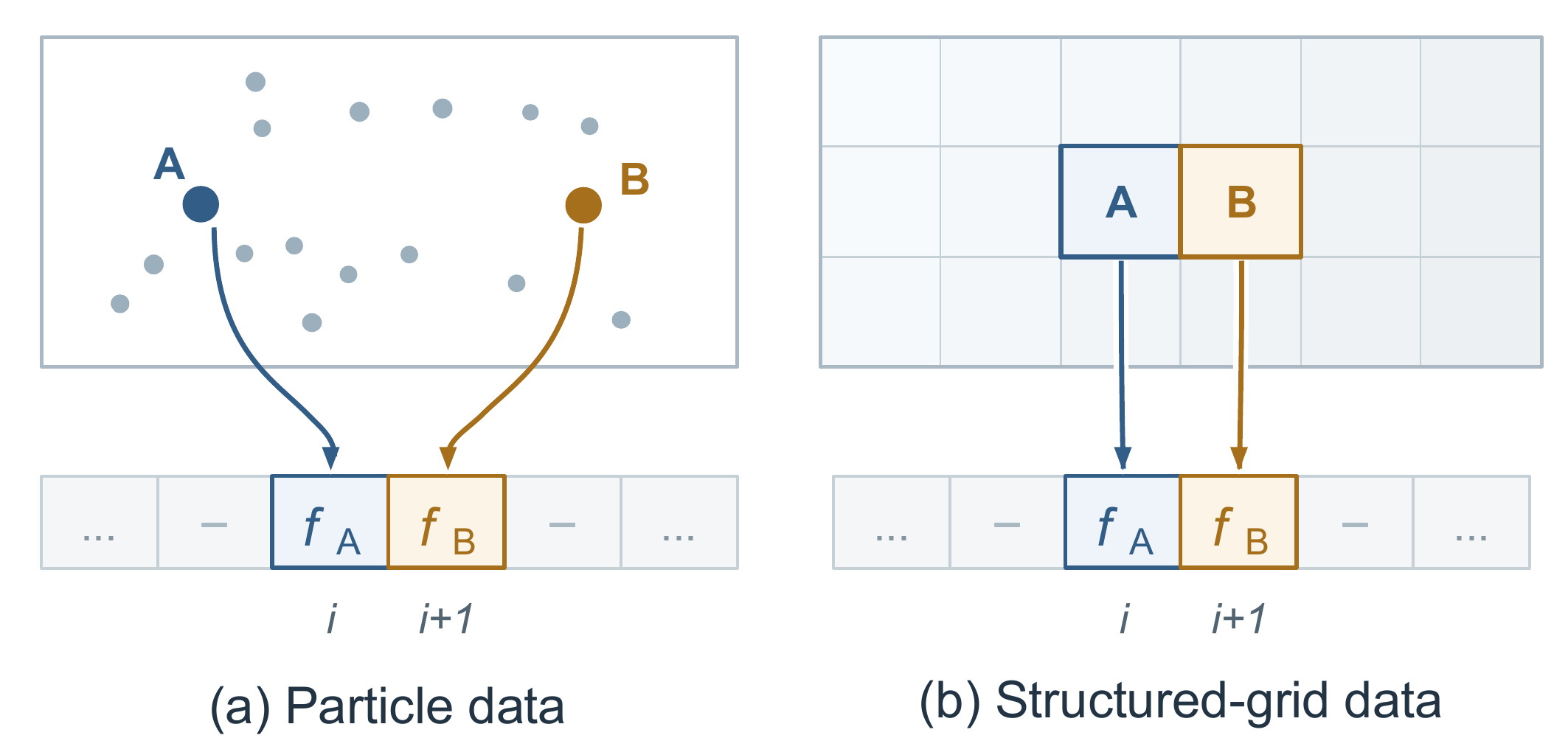}
    \caption{Comparison of particle and structured data}
    \label{fig:layout}
\end{wrapfigure}
 
Data compression is an attractive solution to alleviate storage bottlenecks.  Lossless compression ensures exact data recovery, while it suffers from low compression ratios when applied to massive cosmological particle datasets composed primarily of floating-point data~\cite{lindstrom2014fixed,szinterp,lu2026prism}. Scientific error-bounded lossy compression bridges the gap by permitting controlled errors within user-specified bounds.
\textbf{However, effectively compressing cosmological particle data remains challenging, particularly for velocity fields.} 

Many scientific compressors exploit local smoothness and spatial correlations in structured grid arrays, as shown in Figure~\ref{fig:layout}. Cosmological particle data, however, describe individual particles rather than field values defined on a regular grid, meaning that adjacent data in storage arrays are not necessarily neighbors in physical space, limiting the local correlations available to compressors. 
Prior studies on particle compression~\cite{2025sigmodlcp,2026vldbxnyzip,2022icdemdz} use blocking and value-based reordering, including sorting by space-filling-curve indices, to improve compression ratios. However, particle velocities can vary substantially in both magnitude and direction even within local spatial neighborhoods, undermining the effectiveness of spatial reordering for velocity compression. For example, nearby particles within cosmic haloes can exhibit large velocity differences and move in opposing directions.
Moreover, IDs must be encoded losslessly and efficiently to support tracking while minimizing overall storage overhead.

In this paper, we present \thiswork{}, an error-bounded lossy compressor that adapts to the characteristics of different cosmological particle datasets. We integrate \thiswork{} into the HM workflow and evaluate both its end-to-end performance and its impact on crucial downstream scientific analyses. Our contributions are summarized as follows:

\begin{itemize}
    \item We develop an adaptive compression pipeline for APZ to compress cosmological particle data either with or without IDs. It can leverage particle ID information to organize position and velocity fields on a three-dimensional lattice to expose multidimensional correlations, or leverage velocity interchangeability among particles to enhance local correlation and improve compression ratio.

    \item Our comprehensive experiments show that \thiswork{} achieves up to 235\% higher overall compression ratios under the same error bounds and delivers superior rate-distortion performance.
    
    \item We integrate \thiswork{} into HM through HDF5 filters and evaluate its storage and performance impact within the real cosmological simulation. The integration achieves substantial storage reduction with a maximum observed end-to-end runtime increase of 1.4\%. Evaluations of matter power spectra and halo and subhalo further demonstrate that the reconstructed data can preserve the scientific fidelity required for downstream cosmological analyses.
\end{itemize}

\section{Background and Motivation}
\label{sec:background}

\textbf{Cosmological simulation and downstream analysis.}
Cosmological $N$-body simulations follow the gravitational evolution of particles in an expanding universe, providing a numerical framework for studying hierarchical structure formation. Each particle of cosmological simulation carries a position vector $\mathbf{p}_i=(x_i,y_i,z_i)$ and a velocity vector $\mathbf{v}_i=(vx_i,vy_i,vz_i)$. Outputs may additionally contain persistent IDs that distinguish particles and support tracking across simulation outputs. HM follows this large-volume, dark-matter-only approach, combining a large cosmological volume with fine particle resolution~\cite{hypermillennium}. This combination enables studies of large-scale clustering and massive galaxy clusters while resolving the lower-mass haloes that host faint galaxies. Representative downstream analysis includes power spectrum, halo finder and sub halo analysis. These analyses connect the particle-level matter distribution produced by simulations to the large-scale structure, halo populations, and galaxy formation history of the Universe, which also provide application-level criteria for assessing the scientific impact of lossy compression.


\textbf{Scientific Error-bounded lossy compression.}
Scientific error-bounded lossy compression reduces data size by allowing controlled reconstruction errors. For example, with an absolute error bound $\epsilon$, each original scalar value $x_i$ and its reconstructed value $\hat{x}_i$ satisfy $\lvert x_i-\hat{x}_i\rvert\leq\epsilon$. 
Existing compressors exploit data correlations through different strategies. LCP~\cite{2025sigmodlcp} uses spatial blocking and particle reordering to improve locality for particle data, whereas ZFP~\cite{lindstrom2014fixed} applies decorrelating transforms to regular data blocks and encodes the resulting coefficients.

Here we demonstrate two representative works, which are included in our~\thiswork{} design.
SZo~\cite{szinterp,szo,sz3} targets general scientific arrays using efficient hierarchical interpolation, error-controlled quantization, and adaptive lossless coding. It predicts values from adjacent data and quantizes the prediction residuals. The quantized residuals are then compressed using a tailored lossless coding pipeline.
XnYZip~\cite{2026vldbxnyzip} is designed for particle positions and applies joint three-dimensional quantization. It partitions space into truncated-octahedron cells and maps each point to its cell center, so particles mapped to the same cell share identical coordinates. The quantized coordinates are ordered along space-filling curve and compressed using lossless coding.

\textbf{Motivation.}
Cosmological particle data consist of individual particles with explicit positions and associated attributes. 
Existing compressors tend to handle particle fields independently, overlooking correlations among particle attributes that could improve data organization and prediction. 
Moreover, for datasets with persistent IDs, particle traceability must also be preserved, while the relationships among IDs, positions, and velocities provide additional structure that can be further exploited for compression. Our key insight is that exploiting inter-field correlations can reveal additional compression opportunities beyond those offered by intra-field correlations.

\section{Method}
\label{sec:method}
\begingroup
\setlength{\intextsep}{6pt}

\subsection{Overview}
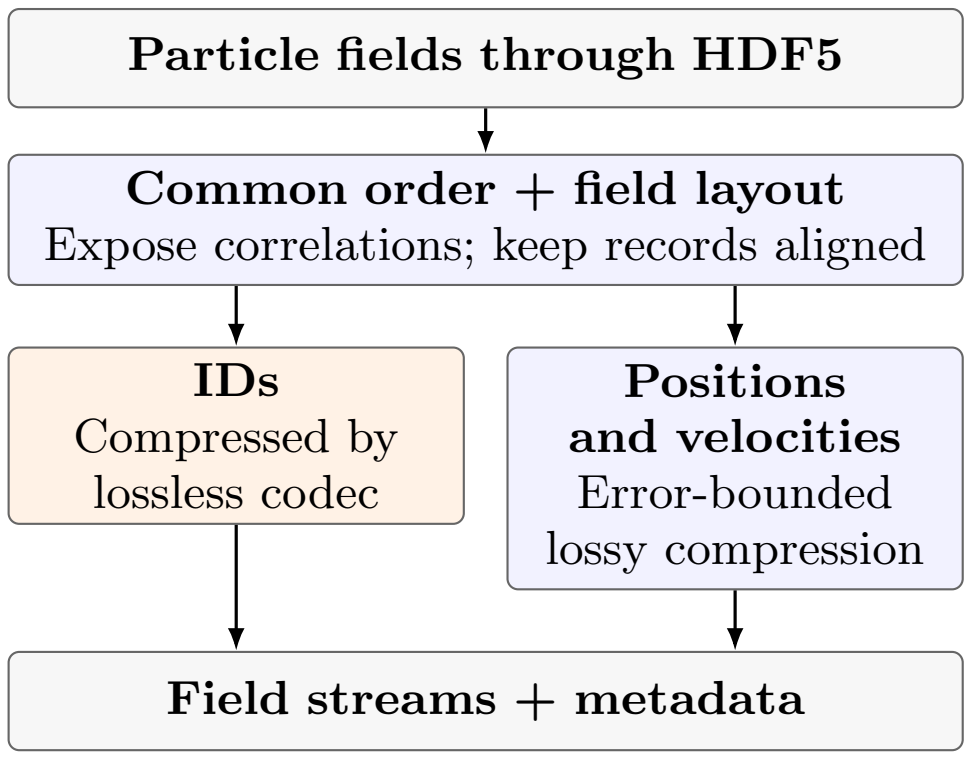
\begin{wrapfigure}{r}{0.46\textwidth}
 \centering
\begin{tikzpicture}[
 font=\fontsize{9}{10.5}\selectfont,
 box/.style={draw=black!60,rounded corners=2pt,align=center,
   text width=6.1cm,minimum height=0.65cm,inner sep=3pt,fill=black!3},
 flow/.style={-{Latex[length=1.5mm]},semithick}]
\node[box] (input) {\textbf{Particle fields through HDF5}};
\node[box,fill=blue!5,below=3mm of input] (order)
 {\textbf{Common order + field layout}\\Expose correlations; keep records aligned};
\node[box,text width=2.8cm,fill=orange!10,
 below=4mm of order.south,xshift=-1.65cm] (ids)
 {\textbf{IDs}\\Compressed by lossless codec};
\node[box,text width=2.8cm,fill=blue!5,
 anchor=north] (fields) at ([xshift=1.65cm]ids.north -| order.south)
 {\textbf{Positions}\\\textbf{and velocities}\\Error-bounded lossy compression};
\node[box,below=4mm of fields.south,xshift=-1.65cm] (package)
 {\textbf{Field streams + metadata}};
\draw[flow] (input) -- (order);
\draw[flow] (order.south -| ids.north) -- (ids.north);
\draw[flow] (order.south -| fields.north) -- (fields.north);
\draw[flow] (ids.south) -- (package.north -| ids.south);
\draw[flow] (fields.south) -- (package.north -| fields.south);
\end{tikzpicture}
 \caption{\thiswork{} organizes particle fields before applying different codecs.}
 \label{fig:overview}
\end{wrapfigure}
\thiswork{} uses a common particle order to coordinate compression across
fields (Fig.~\ref{fig:overview}). HDF5 presents
positions $(x,y,z)$, velocities $(v_x,v_y,v_z)$, and optional IDs as separate
arrays. Their redundancy differs: IDs can form regular integer sequences,
positions exhibit spatial structure, and neighboring particles can have
correlated velocities. \thiswork{} integrates several state-of-the-art compressors targeting different data types and error-preserving principles, including lossless pcodec~\cite{pcodec}, lossy structured-grid scientific compressor SZo~\cite{szo}, and lossy particle compressor XnYZip~\cite{2026vldbxnyzip}.

Two paths exploit the data correlation available in different input formats. For ID-encoded meshes, we apply ID sorting and lattice-layout SZo. For data without explicit IDs, XnYZip positions and tie-sorted SZo velocities are the selected routine. Both preserve complete
particle records: reconstructed rows may follow a different order from
the source file, but each row retains the position, velocity, and exact ID
(when present) of the same particle. Retaining the chosen order avoids
storing a permutation solely to restore file order.

Natively, XnYZip supports only an $L_2$ error bound, which bounds the Euclidean reconstruction error of each three-dimensional point rather than each field. To ensure the $L_\infty$ (maximum) error-bounding for each separate field, \thiswork{} implements a new error-bounding scheme for XnYZip:  
Given an $L_\infty$ error bound, it first maps it to a native $L_2$ tolerance for XnYZip compression, and then stores compact corrections for values that exceed their component bounds. Every reconstructed value is checked against the input error bound after conversion and rounding.

\subsection{Particle Compression}
Algorithm~\ref{alg:particle-compression} summarizes the overall compression pipeline of \thiswork{}, including data preprocessing, per-field compression, and data stream packaging. After exporting fields and deriving
error budgets, the encoder selects the appropriate ordering and field
transforms, and then dispatches each field of data into the corresponding compressors.

\textbf{ID-bearing data: effective compression with ID-sequence-based 3D lattice.}
The ID-bearing particle mesh provides both identity and
spatial information to preserve in the compression. However, storing IDs, even with theoretically optimal compression, adds significant overhead to the overall compression ratio. Thus, instead of sorting data by positional correlation as existing particle-data compressors do, \thiswork{} sorts data by particle ID to minimize ID storage cost, even to near zero.

Furthermore, passing 1D positions and velocities directly to a structured-grid compressor cannot fully utilize SOTA 2D or 3D prediction methods like interpolation ~\cite{szo}, which achieve higher compression ratios than common 1D Lorenzo prediction. Thus, \thiswork{} rearranges each data field on a three-dimensional lattice according to the sorted ID sequence, empowering existing compressors such as SZo to leverage multi-dimensional data correlation in compression.  

\label{sec:particle-compression}
\begin{wrapfloat}{algorithm}{r}{0.57\textwidth}
\captionsetup{font=footnotesize,labelfont=bf,justification=raggedright,
 singlelinecheck=false,skip=4pt}
\caption{\thiswork{} compression pipeline}
\label{alg:particle-compression}
\vspace{4pt}
{\fontsize{9.5}{11.5}\selectfont
\algrenewcommand\algorithmicrequire{Input:}
\algrenewcommand\algorithmicensure{Output:}
\algrenewcommand\algorithmicindent{0.8em}
\algrenewcommand\algorithmiccomment[1]{\hfill{\scriptsize$\triangleright$ #1}}
\begin{algorithmic}[1]
 \Require Snapshot $D$, relative error bound $eb$
 \Ensure Compressed package $C$
 \State $(I, P, V)\gets preprocess(D)$
 \If{$!I.empty()$} \Comment{Data with ID}
  \State $sort\_row((I, P, V), key = I)$ 
  \State $(P_l, V_l)\gets lattice\_layout((I, P, V), key = I)$
  \State $C_I\gets\Call{Pcodec}{I}$ \Comment{ID lossless with Pcodec}
  \State $C_P\gets\Call{SZo}{P_l, eb}$ \Comment{3D Positions lossy with Szo}
  \State $C_V\gets\Call{SZo}{V_l, eb}$\Comment{3D Velocities lossy with Szo}
  \State \Return $pack(C_I, C_P, C_V)$
 \Else\ \Comment{ID-free data}
  \State $eb_{\infty}\gets L_{\infty}(eb)$
  \State $(C_P, Perm)\gets\Call{XnYZip}{P, eb_{\infty}}$\Comment{XnYZip permutation}
  \State $sort(V, key = Perm)$ \Comment{Realign velocities with positions}
  \State $\widehat P\gets\Call{XnYZip\_Decomp}{C_P}$\Comment{Reconstruct positions}
  \For{$(\widehat P_e, V_e)\in equal((\widehat P, V), key = \widehat P)$} \Comment{position ties}
   \State $sort(V_e, key = Hilbert(V_e))$
  \EndFor
  \State $C_V\gets\Call{SZo}{V, eb}$\Comment{3D Velocities lossy with Szo}
  \State \Return $pack(C_P, C_V)$
 \EndIf
\end{algorithmic}}
\vspace{3pt}

\end{wrapfloat}



The ID-derived lattice also predicts positions: each ID identifies a particle's location on the initial simulation mesh. \thiswork{} subtracts this known initial coordinate and stores the particle's displacement instead. This removes the lattice-coordinate trend from the position field, allowing SZo to focus on variations caused by particle motion. For particle $i$ along axis $a$, the normalized current coordinate $u_{i,a}$ is represented as
$u_{i,a}=\ell_{i,a}+e_{i,a}+w_{i,a}$,
where $\ell_{i,a}$ is initial coordinate recovered from the ID, $e_{i,a}$ is periodic displacement, and $w_{i,a}$ is a small integer offset that preserves the original side of periodic boundary. Offsets are stored losslessly.

\thiswork{} then arranges the displacement and velocity components on this lattice and compresses the resulting arrays with SZo. The grid indexes particles by their initial locations, while its values describe their current displacements and velocities. This organization exposes neighboring values along all three axes to SZo's predictors. During decoding, the exact IDs regenerate the initial coordinates; adding the decoded displacements and boundary offsets reconstructs positions. All fields retain the same sorted-ID order, preserving complete particle records.

Afterward, all fields in the input data can be converted to 3-D structured grids. SZo compresses those fields with optimized compression ratio and combines the data stream with minimal overhead to store ID-grid meta-information. 

\Needspace{6\baselineskip}
\textbf{ID-free data: positional spatial coding and velocity tie sorting.}\par\nopagebreak When all particles are identical, the data order can be manipulated more freely, as existing works have done~\cite{2025sigmodlcp,2026vldbxnyzip}. Following this approach, \thiswork{} reorders data using particle positional information to increase data locality. Specifically, \thiswork{} adopts XnYZip to reorder and compress the position fields by jointly compressing position triplets using a grouping and sorting scheme based on truncated octahedron quantization. Unfortunately, if we use XnYZip to compress velocity fields, we would need an additional permutation array in the final compressed data to realign the reconstructed velocities with positions, which causes significant compression-ratio loss because the permutation array is very hard to compress. Meanwhile,  vanilla SZo achieves a poor compression ratio for velocity fields, despite reordering those fields. To overcome this bottleneck and improve the compression ratio for ID-free velocity fields, \thiswork{} develops a tie-sort-based derivation of SZo for these data, as follows.

Notice that position quantization may let nearby particles reconstruct to exactly the same point. For these particles, it can swap velocities with one another, creating a chance to rearrange velocities to achieve a better compression ratio. Within each set of identical decoded positions, \thiswork{} reorders complete velocity vectors using a three-dimensional Hilbert key to bring similar velocities together. This improves the velocity locality passing into SZo, contributing to the total compression rate. The position stream stays unchanged, and no inverse tie sort or stored permutation is needed. Larger runs provide more freedom to improve prediction; the gain is smaller when few positions tie.

Both paths package the field streams and reconstruction metadata for standalone decoding. \thiswork{} measures compression using the entire package, including exact IDs when present, auxiliary streams, and metadata, so that reported gains reflect the storage cost of preserving complete records.
\FloatBarrier
\endgroup

\begin{table}[t]
\centering
\caption{Compression ratios of different compressors. ``-'' indicates that the sorted, contiguous IDs can be reconstructed from the starting ID and particle count without storing an explicit ID array.}
\label{tab:cr}
\renewcommand{\arraystretch}{1.15}
\setlength{\tabcolsep}{3pt}
\resizebox{0.8\linewidth}{!}{%
\begin{tabular}{*{5}{c}>{\columncolor[gray]{0.92}}c*{3}{c}>{\columncolor[gray]{0.92}}c*{2}{c}>{\columncolor[gray]{0.92}}c}
\toprule
\multirow{2}{*}{$\bm{\epsilon}$}
& \multirow{2}{*}{\textbf{Compressor}}
& \multicolumn{4}{c}{\textbf{HM\_1}}
& \multicolumn{4}{c}{\textbf{HM\_2}}
& \multicolumn{3}{c}{\textbf{HACC}} \\
\cmidrule(lr){3-6}\cmidrule(lr){7-10}\cmidrule(lr){11-13}
& & Pos & Vel & ID & Total & Pos & Vel & ID & Total & Pos & Vel & Total \\
\midrule
\multirow{5}{*}{1E-3} & LCP
    & \textbf{114.0} & 4.2 & 6.2 & 7.5
    & \textbf{211.7} & 3.9 & 5.8 & 7.1
    & 36.1 & 3.5 & 6.3 \\
 & XnYZip
    & 77.2 & 4.4 & 6.1 & 7.7
    & 159.2 & 4.7 & 5.9 & 8.0
    & 31.3 & 4.7 & 8.2 \\
 & SZo
    & 12.5 & 6.0 & 5.1 & 7.0
    & 15.8 & 6.3 & 5.3 & 7.7
    & 13.3 & 6.3 & 8.5 \\
 & ZFP
    & 3.0 & 2.8 & 5.1 & 3.2
    & 3.1 & 3.1 & 5.3 & 3.4
    & 2.8 & 3.0 & 2.9 \\
 & \thiswork{}
    & 90.7 & \textbf{9.8} & \textbf{-} & \textbf{23.5}
    & 191.8 & \textbf{10.6} & \textbf{-} & \textbf{26.7}
    & \textbf{38.9} & \textbf{7.2} & \textbf{12.1} \\
\midrule
\multirow{5}{*}{1E-4} & LCP
    & 10.7 & 3.0 & 4.5 & 4.7
    & 13.2 & 3.1 & 5.1 & 5.1
    & 8.8 & 3.0 & 4.5 \\
 & XnYZip
    & 9.5 & 3.1 & 6.2 & 4.9
    & 11.5 & 3.1 & 6.0 & 5.1
    & \textbf{8.8} & 3.0 & 4.5 \\
 & SZo
    & 5.5 & 3.7 & 5.1 & 4.6
    & 6.1 & 3.8 & 5.3 & 4.8
    & 5.6 & \textbf{3.8} & 4.5 \\
 & ZFP
    & 2.2 & 2.2 & 5.1 & 2.6
    & 2.2 & 2.2 & 5.3 & 2.6
    & 2.1 & 2.3 & 2.2 \\
 & \thiswork{}
    & \textbf{12.3} & \textbf{4.9} & \textbf{-} & \textbf{9.3}
    & \textbf{15.9} & \textbf{5.1} & \textbf{-} & \textbf{10.3}
    & \textbf{8.8} & 3.7 & \textbf{5.2} \\
\midrule
\multirow{5}{*}{1E-5} & LCP
    & 5.1 & 2.3 & 4.1 & 3.3
    & 5.6 & 2.3 & 3.8 & 3.4
    & \textbf{4.6} & 2.3 & 3.1 \\
 & XnYZip
    & 4.4 & 2.2 & 6.6 & 3.4
    & 5.2 & 2.2 & 6.3 & 3.6
    & 4.1 & 2.2 & 2.9 \\
 & SZo
    & 3.5 & 2.7 & 5.1 & 3.4
    & 3.7 & 2.8 & 5.3 & 3.5
    & 3.5 & \textbf{2.7} & 3.1 \\
 & ZFP
    & 1.8 & 1.8 & 5.1 & 2.2
    & 1.8 & 1.8 & 5.3 & 2.2
    & 1.8 & 1.9 & 1.8 \\
 & \thiswork{}
    & \textbf{5.4} & \textbf{3.2} & \textbf{-} & \textbf{5.3}
    & \textbf{6.1} & \textbf{3.3} & \textbf{-} & \textbf{5.7}
    & 4.1 & 2.6 & \textbf{3.2} \\
\bottomrule
\end{tabular}%
}
\end{table}
\section{Evaluation}
\subsection{Experiment Setup}
\label{sec:setup}

\textbf{Testbed.}
We conduct experiments on two platforms. Compression ratio and throughput are evaluated on a dual-socket AMD EPYC 9354 (3.2 GHz) with 512 GB of memory. End-to-end HM performance is evaluated on the Sugon 8000 supercomputer, each node with two 64-core Hygon C86-4G 7495 CPUs.

\textbf{Datasets.} We evaluate our framework on three datasets from two representative cosmological applications (HM~\cite{hypermillennium} and HACC~\cite{zhao2020sdrbench}), listed in Table~\ref{tab:datasets}. 

\setlength{\intextsep}{4pt}
\setlength{\columnsep}{10pt}
\begin{wraptable}{r}{0.5\textwidth}
    \centering
    \caption{Cosmological particle datasets.}
    \label{tab:datasets}
    \scriptsize
    \renewcommand{\arraystretch}{1.2}
    \setlength{\tabcolsep}{2.5pt}
    \resizebox{\linewidth}{!}{%
        \begin{tabular}{@{}cccc@{}}
            \toprule
            \textbf{Dataset} &
            \textbf{Particles} &
            \textbf{Size} &
            \textbf{Fields} \\
            \midrule
            HM\_1 & $531{,}441{,}000$ & 17.0 GB &
            $x,y,z,vx,vy,vz,ID$ \\
            HM\_2 & $1{,}728{,}000{,}000$ & 55.3 GB &
            $x,y,z,vx,vy,vz,ID$ \\
            HACC & $280,953,867$ & 6.7 GB &
            $x,y,z,vx,vy,vz$ \\
            \bottomrule
        \end{tabular}%
    }
\end{wraptable}

\textbf{Baselines.}
We compare \thiswork{} with four error-bounded lossy compressors: LCP~\cite{2025sigmodlcp}, XnYZip~\cite{2026vldbxnyzip}, SZo~\cite{szo}, and ZFP~\cite{lindstrom2014fixed}. LCP and XnYZip target particle data, whereas SZo and ZFP target general scientific arrays using prediction-based and transform-based compression, respectively. 
We use a value-range-based relative error bound, denoted by $\epsilon$, and convert it to an absolute error bound $\Delta$ as $\Delta = \epsilon \times \min\{R_x, R_y, R_z\}$, where $R_a = \max_i a_i - \min_i a_i$ denotes the value range of component $a \in \{x,y,z\}$.
XnYZip bounds the $L_2$ distance between original and reconstructed particle positions. For comparison under a common $L_\infty$ error constraint, we evaluate XnYZip using the largest tested $L_2$ error-bound setting whose reconstructed positions satisfy the corresponding $L_\infty$ error target.

\subsection{Compression Ratio and Quality}

\setlength{\intextsep}{4pt}
\setlength{\columnsep}{10pt}

\begin{wrapfigure}[9]{r}{0.67\linewidth}
    \centering
    \captionsetup{
        width=\linewidth,
        font=small,
        justification=centering,
        singlelinecheck=false
    }
    \includegraphics[width=\linewidth]{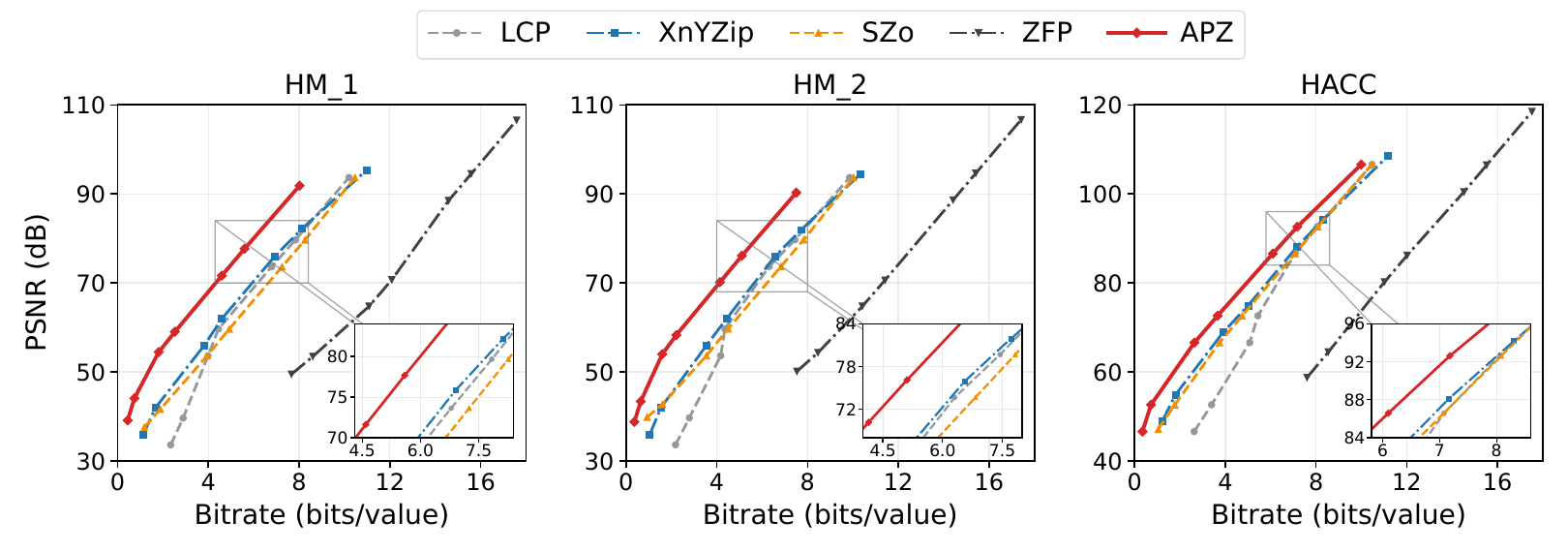}
    \caption{Rate-distortion comparison.}
    \label{fig:rd}
\end{wrapfigure}

We first evaluate the compression ratios and reconstruction quality of \thiswork{} against the baseline compressors. Table~\ref{tab:cr} reports overall compression ratios on three datasets under different error bounds. \thiswork{} achieves the highest overall compression ratio in all evaluated settings, exceeding the best-performing baseline by up to 235\%. These gains primarily come from improved velocity compression and, for HM datasets, efficient representation of persistent IDs.

Figure~\ref{fig:rd} compares the rate-distortion performance of the evaluated compressors, with bitrate and PSNR jointly evaluated over the position and velocity fields. \thiswork{} achieves lower bitrates at comparable reconstruction quality. For example, on HACC at a PSNR of 59 dB, \thiswork{} achieves a 52.4\% higher compression ratio than XnYZip, the best-performing baseline at this quality level, based on linear interpolation between measured points.




\subsection{Throughput and End-to-End Performance}


\begin{figure}[t]
    \centering
    \includegraphics[width=\linewidth]{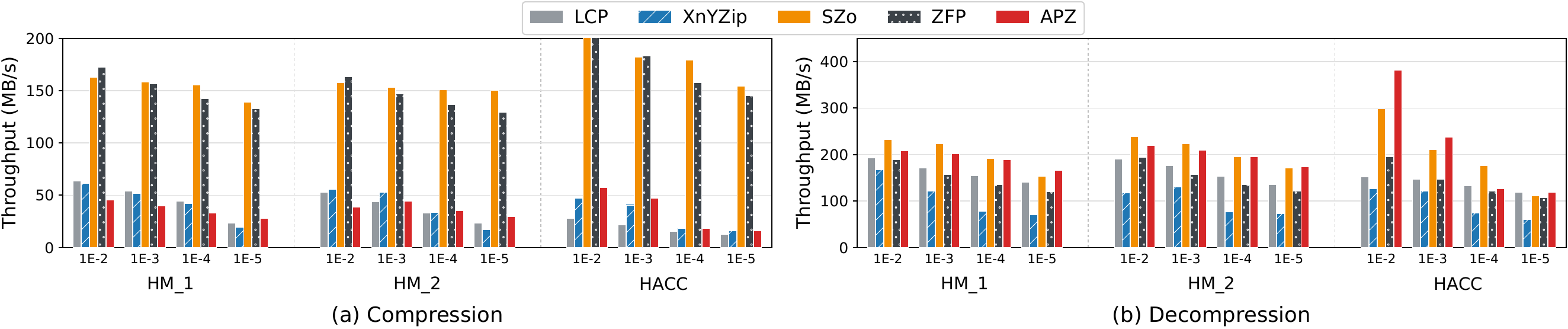}
    \caption{Compression and decompression throughput of
    \thiswork{} and baselines.}
    \label{fig:throughput}
\end{figure}

Figure~\ref{fig:throughput} shows that \thiswork{} delivers lower compression throughput but competitive decompression throughput. To assess its end-to-end performance, we integrate \thiswork{} into the HM workflow via an HDF5 filter under a realistic, high-frequency output schedule (one snapshot every 40 simulation steps). As shown in Table~\ref{tab:e2e}, despite the lower compression throughput, the measured I/O time accounts for less than 0.53\% of the total runtime, suggesting a negligible impact on overall runtime in this workflow.

\setlength{\intextsep}{4pt}
\setlength{\columnsep}{10pt}
\begin{wraptable}{r}{0.3\linewidth}
    \centering
    \small
    \captionsetup{
        width=\linewidth,
        font=small,
        justification=centering,
        singlelinecheck=false
    }
    \caption{End-to-end and I/O time (seconds).}
    \label{tab:e2e}
    \renewcommand{\arraystretch}{1.1}
    \setlength{\tabcolsep}{4pt}
    \resizebox{\linewidth}{!}{%
        \begin{tabular}{ccccc}
            \toprule
            \multirow{2}{*}{$\epsilon$}
            & \multicolumn{2}{c}{\textbf{HM\_1}}
            & \multicolumn{2}{c}{\textbf{HM\_2}} \\
            \cmidrule(lr){2-3}\cmidrule(lr){4-5}
            & Total & I/O & Total & I/O \\
            \midrule
            Original  & 818.9 & 1.1 & 1154.7 & 1.5 \\
            1E-3 & 773.7 & 3.3 & 1130.0 & 5.8 \\
            1E-4 & 775.4 & 3.5 & 1120.3 & 5.8 \\
            1E-5 & 775.3 & 3.7 & 1170.9 & 6.0 \\
            \bottomrule
        \end{tabular}%
    }
\end{wraptable}

\begin{figure}[h]
    \centering
    \begin{subfigure}{.49\linewidth}
        \centering
        \includegraphics[width=\linewidth]{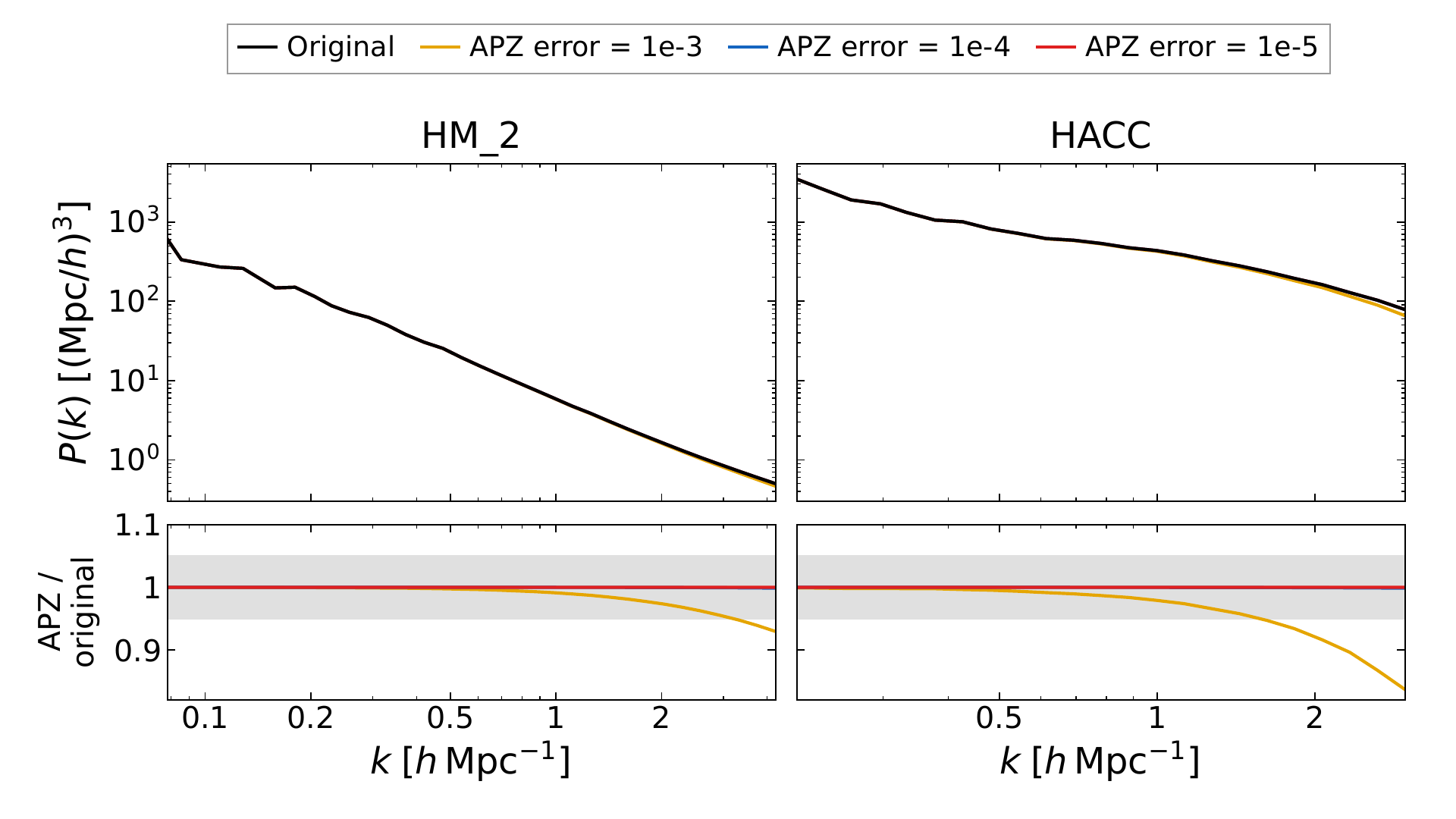}
        \caption{Power spectrum analysis.}
        \label{fig:ps}
    \end{subfigure}
    \begin{subfigure}{.49\linewidth}
        \centering
        \includegraphics[width=\linewidth]{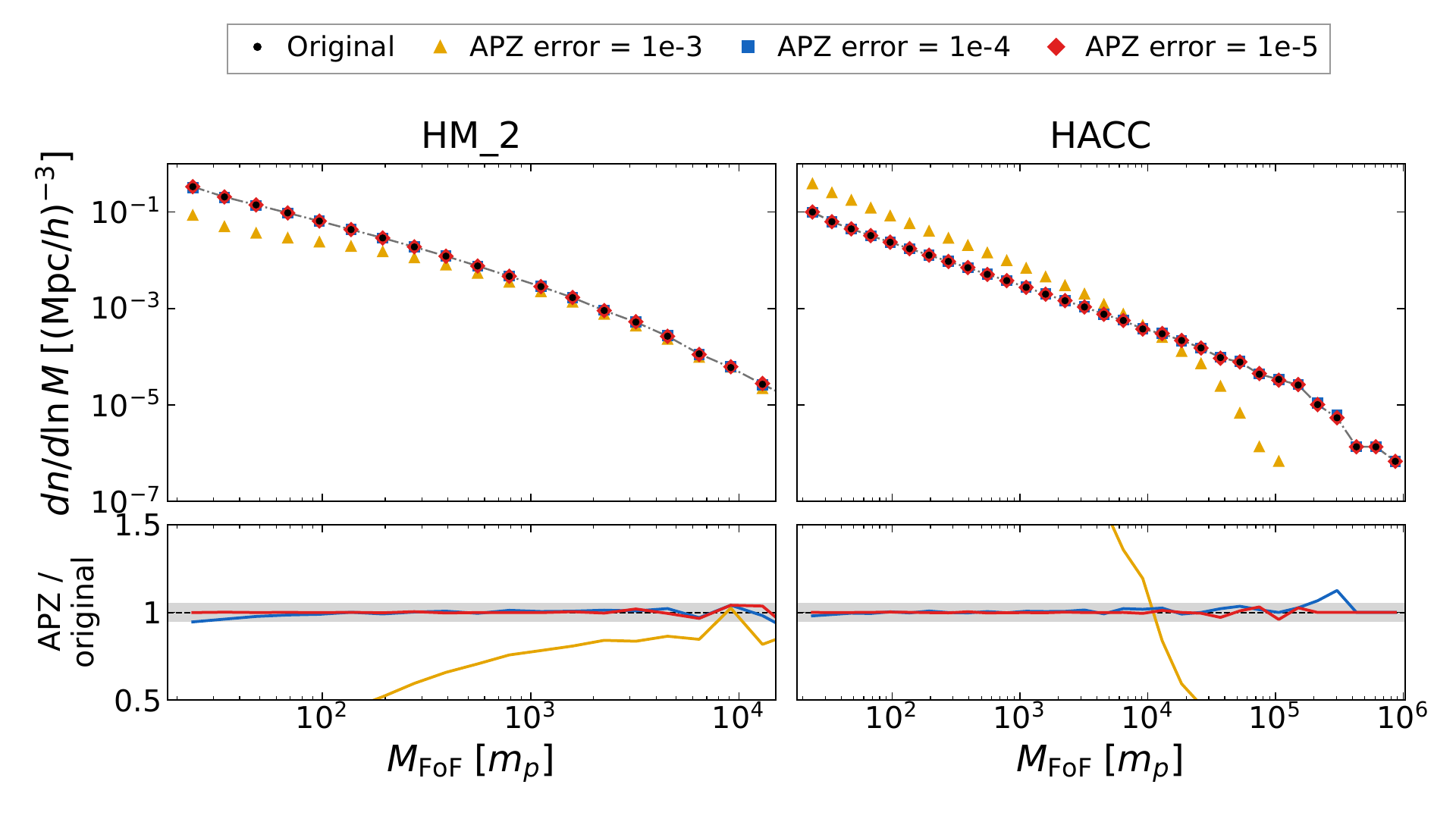}
        \caption{Halo finder analysis.}
        \label{fig:hf}
    \end{subfigure}
    \caption{The power spectrum and halo finder analysis under different error.}
    \label{fig:pshf}
\end{figure}

\subsection{Post-hoc analysis in HyperMillennium}
Finally, we evaluate the impact of \thiswork{} on cosmological post-hoc analyses to assess whether lossy compression preserves scientifically relevant information.

\textbf{Power Spectrum.}
Figure~\ref{fig:ps} compares the original and reconstructed matter power spectra under different error bounds. At 1E-3, the reconstructed spectra closely follow the original spectra at low wavenumbers, although power suppression becomes apparent at higher wavenumbers corresponding to smaller spatial scales. At 1E-4, the maximum relative deviations are only $0.126\%$, $0.128\%$, and $0.132\%$ for HM\_1, HM\_2, and HACC, respectively, indicating that \thiswork{} closely preserves the measured clustering statistics across the evaluated scales.

\textbf{Halo Finder.} Figure~\ref{fig:hf} compares the halo mass functions. At 1E-4, \thiswork{} reproduces the overall halo abundance trends across the HM datasets. For example, HACC shows the smallest relative difference in total halo count, at only $0.87\%$ compared with the original data. These results demonstrate good preservation of the evaluated halo abundance statistics.

\begin{figure}[t]
    \centering
    \begin{subfigure}[t]{.8\linewidth}
        \centering
        \includegraphics[width=\linewidth]{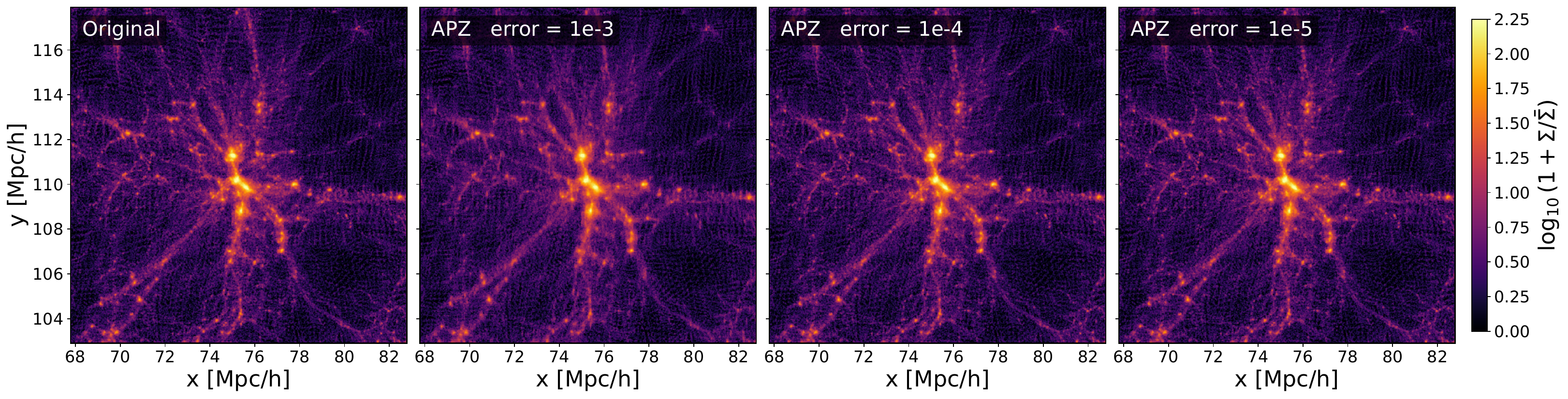}
        \caption{HM\_1.}
        \label{fig:sub810}
    \end{subfigure}\hfill
    \begin{subfigure}[t]{.8\linewidth}
        \centering
        \includegraphics[width=\linewidth]{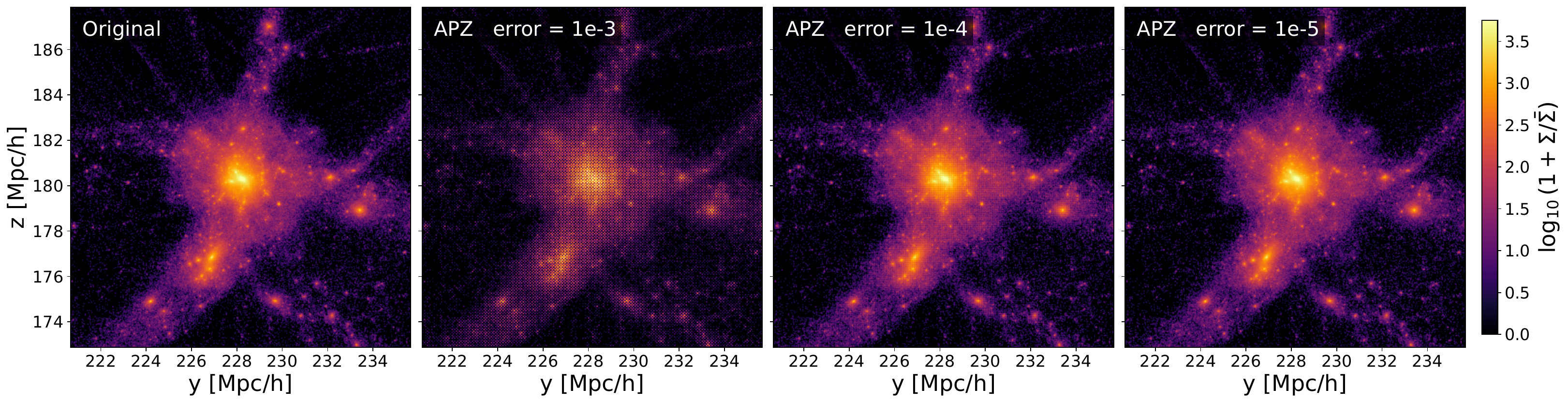}
        \caption{HACC.}
        \label{fig:sub1200}
    \end{subfigure}
\caption{Subhalo-scale structure.}
    \label{fig:subhalo}
\end{figure}

\textbf{Subhalo Structure.}
Subhalos are gravitationally bound structures within larger halos and are important for characterizing small-scale dark-matter structure. Figure~\ref{fig:subhalo} compares projected particle densities in the same regions under different error bounds. The results show decompressed datasets can explicitly reproduce the visible density peaks, surrounding concentrations, and filamentary structures in present error setting. Overall, these representative post-hoc evaluations confirm that \thiswork{} maintains rigorous scientific utility for cosmological analysis pipelines.

\section{Conclusion}
We proposed \thiswork{}, an adaptive lossy compression framework for cosmological particle data with different formats. By exploiting ID-derived lattice structure and reordering velocities within groups of identical reconstructed positions, \thiswork{} exposes field correlations and reduces the storage cost of complete particle records. Experiments on HM and HACC datasets demonstrate up to 235\% higher overall compression ratios than the best-performing baseline.
We integrate \thiswork{} into the HM workflow with negligible impact on real end-to-end performance. Our comprehensive post-hoc evaluations further verify its use for storage-efficient cosmological analysis, demonstrating that matter power spectra, halo abundance statistics, and visible substructure are well preserved at appropriate error bounds.

\Section{Acknowledgments}
The work was also supported by International Partnership Program of Chinese Academy of Sciences (Grant No. 094GJHZ2024019MI).

\Section{References}
\bibliographystyle{IEEEtran}
\bibliography{refs}

\end{document}